\documentclass[10pt]{article}
  \usepackage{PRIMEarxiv}
  \usepackage{listings}
  \usepackage{xcolor}
  \usepackage{amsmath}
  \usepackage{amssymb}
  \usepackage{caption}
  \usepackage[T1]{fontenc}
  \usepackage{tabularx,booktabs}
  \usepackage{ragged2e}
  \usepackage{multirow}
  \usepackage{subcaption}
  \usepackage{tikz}
  \usepackage{enumitem}
  \usepackage{float}
  \usepackage{hyperref}
  \usetikzlibrary{positioning, arrows.meta, fit}

  \hypersetup{
    colorlinks=true,
    linkcolor=black,
    citecolor=blue!50!black,
    urlcolor=blue!50!black,
  }

  \title{Three Million Models Are Not Three Million Compilation Problems}

  \author{
    Mohammed Javed Absar$^1$, Muthu Baskaran$^2$ \\
    $^1$Qualcomm Technologies International, Ltd. \quad
    $^2$Qualcomm Technologies, Inc. \\
    \texttt{\{mabsar, mbaskara\}@qti.qualcomm.com}
  }

\begin{document}

  \maketitle

  \begin{abstract}
  Public model repositories now host millions of machine learning models,
  spanning sub-billion to trillion-parameter systems.
  Examining the decoder-only LLM subset of this model universe
  through the lens of the compilation problem, we show that it
  reduces to a small number of compilation equivalence classes,
  served by a dozen or so kernel families.
  The compilation problem is therefore bounded---but not easy:
  general-purpose compilation does not deliver the efficiency these
  models demand.  The challenge is to identify and categorize the
  specific computational patterns---attention variants, fused
  activations, sparse expert dispatch---and optimize each one
  deeply for the target hardware.
  This paper identifies the equivalence classes, studies what
  drives their specialization, and traces the kernel composition
  of three architecturally distinct families---a dense Transformer,
  a Mixture-of-Experts model, and a latent-attention model---through
  the implementations and kernels in
  vLLM~\cite{kwon2023vllm}.
  \end{abstract}


  \section{Introduction}
  \label{sec:intro}
  Public repositories now list millions of machine learning
  models---the Hugging Face Model Hub alone hosts more than three
  million.\footnote{\url{https://huggingface.co/models}, accessed October 2026.}
  For a compiler writer deciding where to invest engineering effort, the
  obvious question is whether this diversity in model space translates
  to diversity in compilation space.
  This paper investigates that question systematically, analyzing the
  model landscape from the compiler writer's perspective.
  We find that the proliferation---fueled by scaling
  laws~\cite{kaplan2020scaling}---reflects growth in
  model checkpoints rather than growth in computational structure.
  When projected from model space into compilation space, these millions
  of models can be grouped into a much smaller number of
  \emph{compilation equivalence classes}---groups of models that, despite
  differing in weights, training data, and intended task, draw from
  the same small set of computational primitives and differ only in
  which variants are selected and how they are configured together.

  This convergence happens because the changes that matter most to a model
  architect---new training data, LoRA adapters, RLHF
  alignment~\cite{ouyang2022rlhf}, benchmark scores on reasoning,
  mathematics, and code
  generation~\cite{hendrycks2021mmlu,cobbe2021gsm8k,chen2021humaneval}---do
  not necessarily change what the compiler sees.  The compiler cares about operator
  graphs, memory-access patterns, and arithmetic intensity; a large fraction of model-level innovation leaves these
  largely unchanged.

  The convergence operates at two levels. First, a large fraction of published
  models are derivatives of a relatively small set of
  \emph{foundation models}---pre-trained base models such as LLaMA,
  Mistral, Qwen, and Gemma (Table~\ref{tab:fanout}). The derivatives take several forms:
  \emph{Fine-tuning}~\cite{howard2018ulmfit} continues gradient descent from the pre-trained weights
  $W$ on domain-specific data, producing updated weights $W'$ of identical
  shape and identical computation graph.
  \emph{Adapter insertion} (LoRA~\cite{hu2022lora}, QLoRA) freezes each
  layer's weight matrix $W$ and adds a trainable low-rank update $BA$,
  where $A \in \mathbb{R}^{d \times r}$, $B \in \mathbb{R}^{r \times d}$
  ($r \ll d$). During adaptation the layer computes
  $y = (W + BA)x$; once training is complete, $BA$ can be folded into $W$,
  yielding $W' = W + BA$ and recovering the original architecture with no
  additional operations or latency.
  \emph{Quantization} maps $W$ to a lower-precision representation $\hat{W}$,
  typically INT8 or INT4, reducing memory footprint and bandwidth
  requirements while preserving the model's computational graph.
  Practical schemes include GPTQ~\cite{frantar2023gptq} and
  AWQ~\cite{lin2024awq}.
  Quantization does not change \emph{which} kernels are called, but it
  does require precision-specialized \emph{variants} of those kernels
  (e.g., fp8 RMSNorm, int8 activation); Section~\ref{sec:compilation-landscape}
  shows that this is a major source of kernel-level diversity.
  \emph{Model merging} combines the weights of two or more fine-tuned
  derivatives---e.g., using model
  soups~\cite{wortsman2022modelsoup}, TIES~\cite{yadav2023ties},
  DARE~\cite{yu2024dare}, or spherical linear interpolation
  (SLERP)~\cite{goddard2024mergekit}---to produce a single parameter set
  that inherits capabilities from multiple donors, while leaving the
  architecture and computational graph unchanged.
  Unlike Mixture-of-Experts, which introduces routing and expert-dispatch
  operations into the computation graph (Section~\ref{sec:mixtral}),
  weight-space merging leaves the graph unchanged---the compiler generates
  identical kernels and schedules for the merged model as for its donors.

  Table~\ref{tab:fanout} quantifies this derivative proliferation. Smaller models
  ($\sim$7B parameters) attract far more derivatives than larger ones
  ($\sim$70B)---Mistral-7B alone has nearly four thousand---but in every
  case the growth is predominantly in weights rather than in graph topology.

  \begin{table}[t]
  \centering
  \small
  \begin{tabular}{@{}l l r r r r r r@{}}
  \toprule
  \textbf{Base Model} & \textbf{Lab} & \textbf{Lab models} & \textbf{Fine-tunes} & \textbf{Adapters} & \textbf{Quants} & \textbf{Merges} & \textbf{Total} \\
  \midrule
  Mistral-7B-v0.1   & Mistral   & 75      & 949   & 2{,}465 & 194 & 390 & $\sim$4{,}000 \\
  LLaMA-3.1-8B      & Meta      & 70      & 1{,}498 & 1{,}347 & 334 & 71  & $\sim$3{,}250 \\
  Qwen2.5-7B        & Alibaba   & 468     & 970   & 872     & 88  & 138 & $\sim$2{,}070 \\
  Phi-3-mini-4k     & Microsoft & 545     & 1{,}121 & 865   & 181 & 13  & $\sim$2{,}180 \\
  Gemma-2-9B        & Google    & 1{,}135 & 329   & 65      & 54  & 5   & $\sim$450 \\
  LLaMA-3.1-70B     & Meta      & 70      & 71    & 7       & 82  & 16  & $\sim$176 \\
  Qwen2.5-72B       & Alibaba   & 468     & 69    & 3       & 38  & 15  & $\sim$125 \\
  DeepSeek-V3       & DeepSeek  & 105     & 21    & 4       & 4   & --- & $\sim$29 \\
  \bottomrule
  \end{tabular}
  \medskip
  \caption{Number of published derivatives per foundation model
           (Hugging Face, October 2026).
           Fine-tunes and merges share their base model's computation
           graph exactly (only weights differ).
           Adapters (LoRA) share the graph once the low-rank update is
           folded into the base weights; unmerged adapters add
           rank-$r$ projections per adapted layer.
           Quantized variants preserve the same operator graph but
           require precision-specialized kernel implementations
           (e.g., INT8 GEMM).
           Smaller models attract orders of magnitude more derivatives
           than larger ones, but the structural diversity visible to
           the compiler remains narrow.}
  \label{tab:fanout}
  \end{table}

  The second level of reduction is structural. We examine a large number of frontier model
  families and observe that post-2023 designs share a common skeleton---alternating
  attention and feedforward blocks connected by residual connections---with
  variation concentrated in a small number of component choices
  (attention mechanism, feedforward type, normalization,
  positional encoding). Section~\ref{sec:landscape} documents these
  patterns in detail.

  To understand how this structural similarity plays out at the
  compilation level, we study the architecture descriptions in the
  published model papers alongside the model implementations and
  Triton/CUDA kernels in vLLM~\cite{kwon2023vllm}, the most widely
  adopted open-source LLM serving framework.
  We then trace the compilation structure of three architecturally
  distinct families---a dense model (LLaMA~3~\cite{grattafiori2024llama3}),
  a sparse Mixture-of-Experts model
  (Mixtral~\cite{jiang2024mixtral}), and a latent-attention model
  (DeepSeek-V3~\cite{deepseekv3})---analyzing each through
  configuration tables and kernel composition
  (Sections~\ref{sec:llama}--\ref{sec:deepseek}).

  \textbf{This paper makes three contributions:}
  \begin{itemize}[nosep,leftmargin=*]
    \item We classify the eighteen decoder-only LLM families that
      account for the vast majority of Hugging Face deployments into
      four compilation equivalence classes
      (Table~\ref{tab:equiv-classes}), defined by two principal
      axes---attention mechanism (GQA vs.\ MLA) and feedforward type
      (dense vs.\ MoE).
    \item We identify the twelve kernel families
      (Table~\ref{tab:kernel-inventory}, $\sim$50 implementations in
      vLLM~v0.9) that serve all four classes, and show that kernel
      variation is driven by execution regime and quantization format,
      not by model architecture.
    \item We trace the per-layer compilation structure of LLaMA~3,
      Mixtral, and DeepSeek-V3 through vLLM's implementations
      (Listings~\ref{lst:llama-python}--\ref{lst:mixtral-c}),
      hand-fused kernels (Listing~\ref{lst:silu-triton}), and
      fusion maps (Figure~\ref{fig:llama-layer}).
  \end{itemize}

  \textbf{Organization.} The paper builds this picture in stages.
  Section~\ref{sec:landscape} examines eighteen frontier model families
  and documents the operators they share---establishing how narrow the
  computational vocabulary actually is.
  Section~\ref{sec:approach} describes our methodology: using vLLM's
  model implementations and kernel code as the lens into compilation
  structure.
  Section~\ref{sec:structure} presents deep-dives on three
  architecturally distinct families---LLaMA~3
  (Section~\ref{sec:llama}), Mixtral (Section~\ref{sec:mixtral}), and
  DeepSeek-V3 (Section~\ref{sec:deepseek})---documenting the
  per-layer structure, parameter configurations, and kernel
  composition of each.
  Section~\ref{sec:compilation-landscape} then classifies the eighteen
  families into compilation equivalence classes, analyzes the
  kernel families that serve them, and summarizes the compilation
  challenges each class introduces.
  Section~\ref{sec:related} discusses related work and compilation paths.
  Section~\ref{sec:conclusion} concludes.

  \section{Model Architectures Landscape}
  \label{sec:landscape}

  \begin{table*}[t]
  \centering
  \small
  \renewcommand{\arraystretch}{1.35}
  \begin{tabular}{@{}l l l l@{}}
  \toprule
  \textbf{Category} & \textbf{Operator} & \textbf{Formula} & \textbf{Used by} \\
  \midrule

  \multirow{3}{*}{\textbf{Activation}}
    & ReLU
    & $\max(0,\, x)$
    & Classic MLPs \\
    & SiLU (Swish)
    & $x \cdot \sigma(x)$ \quad\scriptsize{$\sigma(x) = 1/(1+e^{-x})$}
    & SwiGLU models \\
    & GELU~\cite{hendrycks2016gelu}
    & $x \cdot \Phi(x)$ \quad\scriptsize{where $\Phi$ is the Gaussian CDF}
    & GeGLU models, GPT-2/3 \\

  \midrule
  \multirow{2}{*}{\textbf{Norm.}}
    & LayerNorm
    & $\displaystyle\frac{x - \mu}{\sqrt{\sigma^2 + \varepsilon}}\,\gamma + \beta$
      \quad\scriptsize{$\mu{=}\text{mean}(x),\;\sigma^2{=}\text{var}(x)$}
    & GPT-2/3, BLOOM, Falcon \\
    & RMSNorm
    & $\displaystyle\frac{x}{\sqrt{\frac{1}{d}\sum x_i^2 + \varepsilon}}\;\gamma$
    & LLaMA, Qwen, Gemma, Mixtral, Phi, DeepSeek \\

  \midrule
  \multirow{3}{*}{\textbf{FFN}}
    & GELU MLP
    & $\text{GELU}(x\,W_1 + b_1)\,W_2 + b_2$
    & GPT-2/3, BLOOM, Falcon \\
    & SwiGLU
    & $\bigl(\text{SiLU}(x\,W_g) \odot x\,W_u\bigr)\,W_d$
    & LLaMA, Qwen, Mixtral, DeepSeek \\
    & GeGLU
    & $\bigl(\text{GELU}(x\,W_g) \odot x\,W_u\bigr)\,W_d$
    & Gemma, Phi \\

  \midrule
  \multirow{4}{*}{\textbf{Attention}}
    & MHA
    & $\text{softmax}\!\bigl(\frac{QK^\top}{\sqrt{d_k}}\bigr)\,V$
      \quad\scriptsize{$h$ Q heads, $h$ KV heads}
    & GPT, LLaMA~1 \\
    & MQA
    & same; 1 shared KV head for all $h$ Q heads
    & PaLM, Falcon-40B \\
    & GQA
    & same; $g$ KV heads, each shared by $h/g$ Q heads
    & LLaMA~2/3, Qwen, Mixtral, Gemma, Phi \\
    & MLA
    & $Q{,}K{,}V$ decompressed from low-rank latent $c$
    & DeepSeek-V2/V3, Kimi~K2 \\

  \midrule
  \multirow{3}{*}{\textbf{Pos.\ enc.}}
    & Learned
    & $x + E_{\text{pos}}[i]$
    & GPT-2/3 \\
    & ALiBi
    & $\text{scores}_{ij} \mathrel{-} m \cdot |i{-}j|$
      \quad\scriptsize{linear bias on attention scores}
    & BLOOM \\
    & RoPE
    & $R_\theta^{(i)}\,q,\; R_\theta^{(i)}\,k$
      \quad\scriptsize{rotation matrix applied to Q,K pairs}
    & Most post-2023 models \\

  \bottomrule
  \end{tabular}
  \renewcommand{\arraystretch}{1.0}
  \medskip
  \caption{Sub-layer operators in frontier LLMs.
           $W_1, W_2$ are up/down projections (2~matmuls);
           $W_g, W_u, W_d$ are the gate, up, and down
           projections of gated variants (3~matmuls);
           $\odot$ is element-wise multiply.}
  \label{tab:operators}
  \end{table*}

  This section examines the operators that make up modern
  Transformer layers and traces how they have changed across
  model generations.
  The original Transformer~\cite{vaswani2017attention} established a
  repeating structure of alternating attention and feedforward blocks
  connected by residual connections. Since then, individual components
  within this structure have been replaced or extended, while some
  models---notably Mixture-of-Experts variants and state-space
  hybrids such as Jamba~\cite{lieber2024jamba}---have introduced
  more substantial structural changes. We examine each component
  in turn.

  The attention mechanism has been adapted in several ways to reduce
  inference-time KV-cache costs.
  Multi-Query Attention~\cite{shazeer2019fast} (MQA) and Grouped-Query
  Attention~\cite{ainslie2023gqa} (GQA) share key-value heads across
  multiple query heads, with GQA offering a middle ground between the
  memory efficiency of MQA and the modeling capacity of the original
  Multi-Head Attention~\cite{vaswani2017attention} (MHA).
  Multi-head Latent Attention~\cite{deepseekv2} (MLA) takes a different
  approach, compressing key-value state into a low-rank latent
  representation ($d_c \ll d$) and caching that rather than full per-head
  key and value tensors.
  From the compiler's perspective, all four variants compute the same
  scaled dot-product; they differ in how many key-value heads are
  materialized and cached, which changes tensor shapes and memory layout
  but not the core arithmetic.

  Feedforward layers have evolved from plain MLPs to gated variants
  such as SwiGLU and GeGLU~\cite{dauphin2017glu,shazeer2020glu} (see Table~\ref{tab:operators} for
  formulas). At larger scales, several frontier models replace the dense
  feedforward block with a sparse Mixture-of-Experts (MoE) layer that
  routes each token to $k$ of $E$ expert
  networks~\cite{shazeer2017moe,fedus2022switch,jiang2024mixtral,deepseekv3,kimik2},
  though dense gated FFNs remain the norm in many widely deployed families.
  For the compiler, this is the most consequential substitution in the
  table: a dense FFN has static shapes determined at compile time,
  whereas an MoE layer introduces data-dependent routing that makes
  per-expert token counts unknown until runtime.

  Positional encoding has evolved from learned absolute
  embeddings~\cite{radford2019language} to Rotary Position Embeddings
  (RoPE)~\cite{su2021roformer}, which apply a position-dependent rotation
  $R_\theta^{(i)} \in \mathbb{R}^{d_k \times d_k}$ to query and key vectors
  at position~$i$. Alternative approaches include
  ALiBi~\cite{press2022alibi}, while methods such as
  YaRN~\cite{peng2023yarn} extend the effective context length of
  RoPE-based models through positional scaling and extrapolation.
  LayerNorm~\cite{ba2016layernorm} has largely been replaced by
  RMSNorm~\cite{zhang2019rmsnorm}, which normalizes activations as
  $\hat{x} = x / \text{RMS}(x)$ without the mean-centering step.

  Table~\ref{tab:operators} gives the mathematical definitions of
  these operators, and Table~\ref{tab:landscape} shows which ones each
  frontier model family uses.
  Surveying eighteen frontier model families from
  2019 to 2025 (Table~\ref{tab:landscape}),
  most post-2023 models have adopted RMSNorm, RoPE,
  GQA (or MLA), and gated feedforward variants, with Mixture-of-Experts as
  a major remaining axis of divergence.
  Other architectures remain important in production workloads---convolutional neural networks
  (CNNs)~\cite{he2015resnet} for real-time object detection, diffusion
  models built on the U-Net for image synthesis, and state-space models
  such as Mamba~\cite{gu2023mamba}---though
  recent frontier image generators have increasingly adopted the Diffusion
  Transformer~\cite{peebles2023dit}, and hybrid architectures such as
  Jamba~\cite{lieber2024jamba} interleave SSM layers with Transformer
  layers. The Transformer~\cite{vaswani2017attention}
  has become the most widely used computational substrate across language,
  vision~\cite{dosovitskiy2021vit}, speech~\cite{radford2023whisper}, and
  image generation.

  \begin{table*}[h!]
  \centering
  \small
  \begin{tabular}{@{}l c c c c r@{}}
  \toprule
  \textbf{Model} & \textbf{Attention} & \textbf{FFN} & \textbf{Norm} & \textbf{Pos.\ Enc.} & \textbf{Sizes} \\
  \midrule
  GPT-2~\cite{radford2019language}      & MHA     & GELU MLP        & LayerNorm & Learned    & 0.1--1.5B \\
  GPT-3~\cite{brown2020gpt3}            & MHA     & GELU MLP        & LayerNorm & Learned    & 0.1--175B \\
  BLOOM~\cite{workshop2022bloom}         & MHA     & GELU MLP        & LayerNorm & ALiBi      & 176B \\
  PaLM~\cite{chowdhery2022palm}         & MQA     & SwiGLU          & LayerNorm & RoPE       & 8--540B \\
  LLaMA~\cite{touvron2023llama}         & MHA     & SwiGLU          & RMSNorm  & RoPE       & 7--65B \\
  LLaMA 2~\cite{touvron2023llama2}      & MHA/GQA & SwiGLU          & RMSNorm  & RoPE       & 7--70B \\
  Falcon~\cite{almazrouei2023falcon}    & MQA/GQA & GELU MLP        & LayerNorm & RoPE       & 7--180B \\
  \midrule
  Mistral~\cite{jiang2023mistral}       & GQA+SW  & SwiGLU          & RMSNorm  & RoPE       & 7B \\
  Mixtral~\cite{jiang2024mixtral}       & GQA     & MoE (8e, top-2) & RMSNorm  & RoPE       & 8$\times$7B \\
  Gemma~\cite{gemma1}                   & MQA/MHA & GeGLU           & RMSNorm  & RoPE       & 2--7B \\
  Gemma 2~\cite{gemma2}                 & GQA+L/G & GeGLU           & RMSNorm* & RoPE       & 2--27B \\
  LLaMA 3~\cite{grattafiori2024llama3}  & GQA     & SwiGLU          & RMSNorm  & RoPE       & 8--405B \\
  Qwen 2~\cite{yang2024qwen2}           & GQA     & SwiGLU/MoE      & RMSNorm  & RoPE+YaRN  & 0.5--72B \\
  Phi-3~\cite{abdin2024phi3}            & GQA     & GeGLU           & RMSNorm  & RoPE       & 3.8--14B \\
  DeepSeek-V2~\cite{deepseekv2}         & MLA     & MoE (160e, top-6) & RMSNorm & RoPE      & 236B/21B \\
  DeepSeek-V3~\cite{deepseekv3}         & MLA     & MoE (256e, top-8) & RMSNorm & RoPE      & 671B/37B \\
  Kimi K2~\cite{kimik2}                 & MLA     & MoE (384e, top-8) & RMSNorm & RoPE+YaRN & 1T/32B \\
  \midrule
  Jamba~\cite{lieber2024jamba}           & GQA+SSM & SwiGLU+Mamba    & RMSNorm  & None       & 52B/12B \\
  \bottomrule
  \end{tabular}

  \medskip
  {\footnotesize SW = sliding window; L/G = interleaved local/global; RMSNorm* = pre{+}post norm; MoE sizes as total/active.}

  \caption{Architectural components of frontier LLM families.
           Post-2023 models predominantly use RMSNorm, RoPE, GQA or MLA, and
           gated FFN variants. Section~\ref{sec:structure} traces how
           these differences manifest in three representative families
           (LLaMA~3, Mixtral, DeepSeek-V3).}
  \label{tab:landscape}
  \end{table*}

  This architectural convergence is independently visible in how
  models are \emph{authored}: Hugging Face's
  Transformers~v5~\cite{wolf2020transformers,hf2025transformersv5}
  makes the shared structure explicit through class inheritance,
  and ecosystem-scale studies document the same
  pattern~\cite{laufer2025anatomy,horwitz2025atlas}
  (Section~\ref{sec:related}).
  Our contribution is to show that this reuse collapses further
  when projected into compilation space.

  \section{Methodology: From Model Space to Compilation Space}
  \label{sec:approach}

  A model architect evaluates design choices---attention variant, expert
  count, normalization scheme---by their effect on \emph{statistical}
  properties: scores on standard benchmarks such as MMLU, GSM8K, and
  HumanEval~\cite{hendrycks2021mmlu,cobbe2021gsm8k,chen2021humaneval}.
  A compiler writer evaluates the same
  choices by their effect on \emph{computational} properties: arithmetic
  intensity, memory-access patterns, and the shape and data-dependence of
  the resulting operator graph. The same architectural decision can be
  significant in one view and largely similar in the other: replacing SwiGLU
  with GeGLU changes the activation function but preserves the
  three-matmul dataflow; adopting Mixture-of-Experts replaces a static
  shape with a data-dependent dispatch, a minor change in model-quality
  terms but a fundamental change in how the compiler tiles and schedules
  work. This paper adopts the compiler writer's viewpoint throughout:
  every model is a \emph{workload}---a computation graph whose nodes are
  operators and whose edges are tensors---and the question is not what
  the model learns but what it computes and how that computation can be
  mapped efficiently to hardware.

  \paragraph{Narrowing the scope.}
  The three million models on Hugging Face span diverse task categories:
  roughly 419{,}000 are tagged as text generation (decoder-only LLMs),
  123{,}000 as text classification (predominantly BERT-family encoders),
  111{,}000 as text-to-image (diffusion models), 78{,}000 as
  reinforcement learning, 41{,}000 as vision--language models, 37{,}000
  as speech recognition, and smaller counts for other tasks.
  Text-generation models---the focus of this paper---constitute the
  largest single category and account for a substantial share of production deployments.
  As established in Section~\ref{sec:intro}, these millions of models
  trace back to a small number of foundation-model families, and it is
  these families whose structure matters to the compiler.

  \paragraph{Method.}
  We use vLLM~\cite{kwon2023vllm}, the most widely adopted open-source
  LLM serving framework, as our lens into the compilation landscape.
  vLLM's model registry covers the major foundation-model families
  (LLaMA, Qwen, Gemma, Mixtral, DeepSeek, Phi, Falcon, and others)
  through roughly 270 model implementation files, each implementing one
  or more architecture variants. Because derivatives preserve their base
  model's architecture, these 270 implementations cover not just the
  foundation models but the hundreds of thousands of derivatives built on
  top of them.

  For each model family we examine two levels of structure. First, the
  \emph{model-level implementation}---a single Python file such as
  \texttt{llama.py}---which reveals the top-level loop over decoder
  layers, the per-layer skeleton of alternating attention and feedforward
  blocks, and the sub-layer composition (normalization, projection,
  activation, residual connection). Second, the \emph{kernel-level
  implementations}---the Triton and CUDA code that vLLM dispatches for
  each sub-layer---which reveal the actual compilation targets: tiling
  strategies, memory-access patterns, precision boundaries, and fusion
  decisions that the serving framework has already made by hand.

  We repeat this inspection across several architecturally
  distinct families: a dense model (LLaMA~3~\cite{grattafiori2024llama3}),
  a Mixture-of-Experts model (Mixtral~\cite{jiang2024mixtral}), and a
  latent-attention model (DeepSeek-V3~\cite{deepseekv3}). The goal is to
  identify precisely where the computation graphs diverge and where they
  remain shared---and to characterize, from the compiler's perspective,
  how these architectural differences translate into compilation differences.

  \section{Deep-Dive: Three Representative Families}
  \label{sec:structure}

  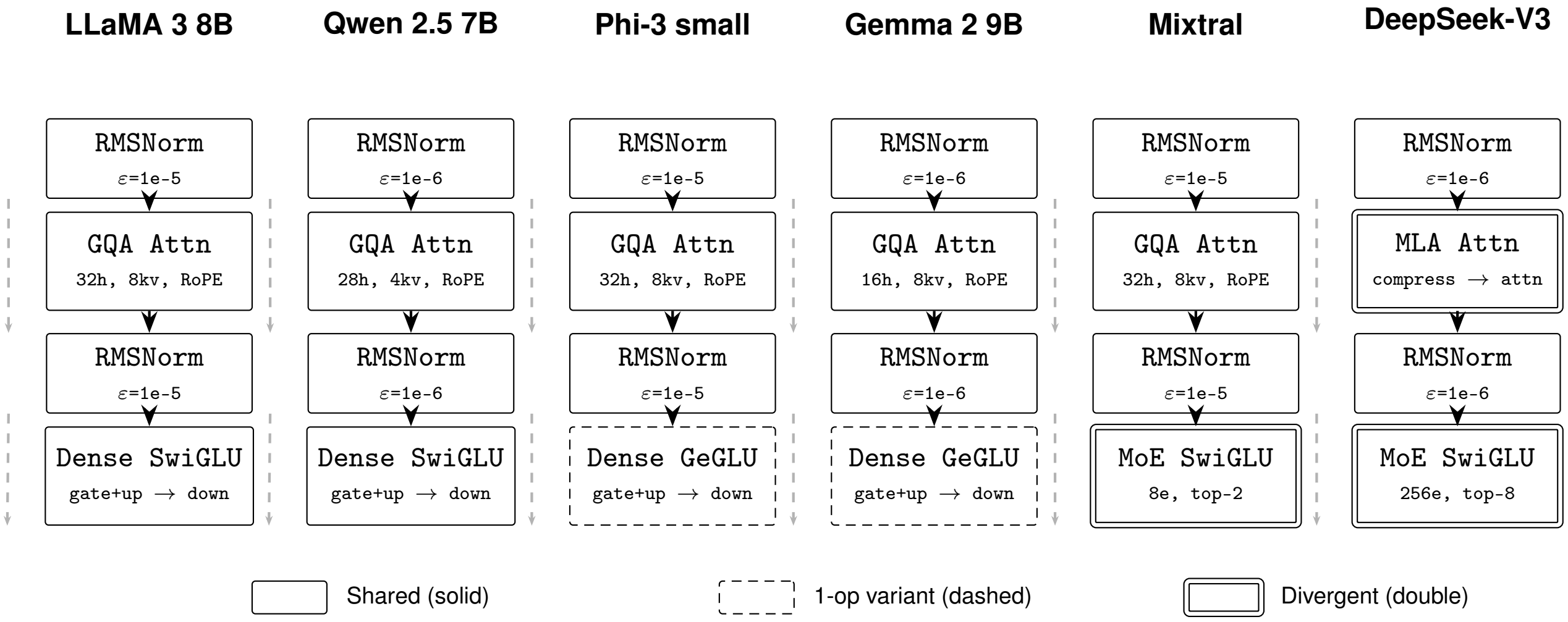
\begin{figure*}[t]
  \centering
  \begin{tikzpicture}[
    block/.style={
      draw, rounded corners=1pt, minimum width=2.2cm, minimum height=0.6cm,
      font=\footnotesize\ttfamily, align=center
    },
    tallblock/.style={
      block, minimum height=1.05cm
    },
    shared/.style={block, fill=white, draw=black, minimum height=0.85cm},
    shared2/.style={tallblock, fill=white, draw=black},
    varies/.style={tallblock, fill=white, draw=black, double, double distance=1.2pt},
    nearlysame/.style={tallblock, fill=white, draw=black, densely dashed},
    lbl/.style={font=\footnotesize\sffamily\bfseries, anchor=south},
    residual/.style={dashed, thick, gray!60, -{Stealth[length=3pt]}},
  ]

  \node[lbl] at (0, 1.2) {LLaMA 3 8B};
  \node[shared]  (a-norm1) at (0,  0)    {RMSNorm\\{\tiny $\varepsilon$=1e-5}};
  \node[shared2] (a-attn)  at (0, -1.1)  {GQA Attn\\{\tiny 32h, 8kv, RoPE}};
  \node[shared]  (a-norm2) at (0, -2.3)  {RMSNorm\\{\tiny $\varepsilon$=1e-5}};
  \node[shared2] (a-ffn)   at (0, -3.4)  {Dense SwiGLU\\{\tiny gate+up $\to$ down}};

  \draw[-{Stealth}, thick] (a-norm1) -- (a-attn);
  \draw[-{Stealth}, thick] (a-attn)  -- (a-norm2);
  \draw[-{Stealth}, thick] (a-norm2) -- (a-ffn);
  \draw[residual] ([xshift=-0.4cm]a-norm1.south west)
                -- ([xshift=-0.4cm]a-norm2.north west);
  \draw[residual] ([xshift=-0.4cm]a-norm2.south west)
                -- ([xshift=-0.4cm]a-ffn.south west);

  \node[lbl] at (2.8, 1.2) {Qwen 2.5 7B};
  \node[shared]  (b-norm1) at (2.8,  0)    {RMSNorm\\{\tiny $\varepsilon$=1e-6}};
  \node[shared2] (b-attn)  at (2.8, -1.1)  {GQA Attn\\{\tiny 28h, 4kv, RoPE}};
  \node[shared]  (b-norm2) at (2.8, -2.3)  {RMSNorm\\{\tiny $\varepsilon$=1e-6}};
  \node[shared2] (b-ffn)   at (2.8, -3.4)  {Dense SwiGLU\\{\tiny gate+up $\to$ down}};

  \draw[-{Stealth}, thick] (b-norm1) -- (b-attn);
  \draw[-{Stealth}, thick] (b-attn)  -- (b-norm2);
  \draw[-{Stealth}, thick] (b-norm2) -- (b-ffn);
  \draw[residual] ([xshift=-0.4cm]b-norm1.south west)
                -- ([xshift=-0.4cm]b-norm2.north west);
  \draw[residual] ([xshift=-0.4cm]b-norm2.south west)
                -- ([xshift=-0.4cm]b-ffn.south west);

  \node[lbl] at (5.6, 1.2) {Phi-3 small};
  \node[shared]  (c-norm1) at (5.6,  0)    {RMSNorm\\{\tiny $\varepsilon$=1e-5}};
  \node[shared2] (c-attn)  at (5.6, -1.1)  {GQA Attn\\{\tiny 32h, 8kv, RoPE}};
  \node[shared]  (c-norm2) at (5.6, -2.3)  {RMSNorm\\{\tiny $\varepsilon$=1e-5}};
  \node[nearlysame] (c-ffn) at (5.6, -3.4) {Dense GeGLU\\{\tiny gate+up $\to$ down}};

  \draw[-{Stealth}, thick] (c-norm1) -- (c-attn);
  \draw[-{Stealth}, thick] (c-attn)  -- (c-norm2);
  \draw[-{Stealth}, thick] (c-norm2) -- (c-ffn);
  \draw[residual] ([xshift=-0.4cm]c-norm1.south west)
                -- ([xshift=-0.4cm]c-norm2.north west);
  \draw[residual] ([xshift=-0.4cm]c-norm2.south west)
                -- ([xshift=-0.4cm]c-ffn.south west);

  \node[lbl] at (8.4, 1.2) {Gemma 2 9B};
  \node[shared]  (d-norm1) at (8.4,  0)    {RMSNorm\\{\tiny $\varepsilon$=1e-6}};
  \node[shared2] (d-attn)  at (8.4, -1.1)  {GQA Attn\\{\tiny 16h, 8kv, RoPE}};
  \node[shared]  (d-norm2) at (8.4, -2.3)  {RMSNorm\\{\tiny $\varepsilon$=1e-6}};
  \node[nearlysame] (d-ffn) at (8.4, -3.4) {Dense GeGLU\\{\tiny gate+up $\to$ down}};

  \draw[-{Stealth}, thick] (d-norm1) -- (d-attn);
  \draw[-{Stealth}, thick] (d-attn)  -- (d-norm2);
  \draw[-{Stealth}, thick] (d-norm2) -- (d-ffn);
  \draw[residual] ([xshift=-0.4cm]d-norm1.south west)
                -- ([xshift=-0.4cm]d-norm2.north west);
  \draw[residual] ([xshift=-0.4cm]d-norm2.south west)
                -- ([xshift=-0.4cm]d-ffn.south west);

  \node[lbl] at (11.2, 1.2) {Mixtral};
  \node[shared]  (e-norm1) at (11.2,  0)    {RMSNorm\\{\tiny $\varepsilon$=1e-5}};
  \node[shared2] (e-attn)  at (11.2, -1.1)  {GQA Attn\\{\tiny 32h, 8kv, RoPE}};
  \node[shared]  (e-norm2) at (11.2, -2.3)  {RMSNorm\\{\tiny $\varepsilon$=1e-5}};
  \node[varies]  (e-ffn)   at (11.2, -3.4)  {MoE SwiGLU\\{\tiny 8e, top-2}};

  \draw[-{Stealth}, thick] (e-norm1) -- (e-attn);
  \draw[-{Stealth}, thick] (e-attn)  -- (e-norm2);
  \draw[-{Stealth}, thick] (e-norm2) -- (e-ffn);
  \draw[residual] ([xshift=-0.4cm]e-norm1.south west)
                -- ([xshift=-0.4cm]e-norm2.north west);
  \draw[residual] ([xshift=-0.4cm]e-norm2.south west)
                -- ([xshift=-0.4cm]e-ffn.south west);

  \node[lbl] at (14.0, 1.2) {DeepSeek-V3};
  \node[shared]  (f-norm1) at (14.0,  0)    {RMSNorm\\{\tiny $\varepsilon$=1e-6}};
  \node[varies]  (f-attn)  at (14.0, -1.1)  {MLA Attn\\{\tiny compress $\to$ attn}};
  \node[shared]  (f-norm2) at (14.0, -2.3)  {RMSNorm\\{\tiny $\varepsilon$=1e-6}};
  \node[varies]  (f-ffn)   at (14.0, -3.4)  {MoE SwiGLU\\{\tiny 256e, top-8}};

  \draw[-{Stealth}, thick] (f-norm1) -- (f-attn);
  \draw[-{Stealth}, thick] (f-attn)  -- (f-norm2);
  \draw[-{Stealth}, thick] (f-norm2) -- (f-ffn);
  \draw[residual] ([xshift=-0.4cm]f-norm1.south west)
                -- ([xshift=-0.4cm]f-norm2.north west);
  \draw[residual] ([xshift=-0.4cm]f-norm2.south west)
                -- ([xshift=-0.4cm]f-ffn.south west);

  \node[shared, minimum width=0.8cm, minimum height=0.35cm, font=\scriptsize\ttfamily]
    (leg1) at (1.5, -4.7) {~};
  \node[font=\scriptsize\sffamily, right=0.08cm of leg1] {Shared (solid)};

  \node[nearlysame, minimum width=0.8cm, minimum height=0.35cm, font=\scriptsize\ttfamily]
    (leg3) at (6.5, -4.7) {~};
  \node[font=\scriptsize\sffamily, right=0.08cm of leg3] {1-op variant (dashed)};

  \node[varies, minimum width=0.8cm, minimum height=0.35cm, font=\scriptsize\ttfamily]
    (leg4) at (11.5, -4.7) {~};
  \node[font=\scriptsize\sffamily, right=0.08cm of leg4] {Divergent (double)};

  \end{tikzpicture}
  \caption{Per-layer decoder skeleton of six model families.
           Solid blocks are shared across all six models;
           dashed blocks mark single-op variants
           (Gemma~2 and Phi-3 small use GeGLU instead of SwiGLU,
           preserving the gate-up/down structure).
           Double-border blocks are structurally divergent: Mixtral replaces
           the dense FFN with MoE dispatch; DeepSeek-V3 diverges in both
           attention (MLA) and feedforward (scaled MoE).}
  \label{fig:skeleton-diff}
  \end{figure*}

  We now apply the analysis methodology described in
  Section~\ref{sec:approach} to three architecturally distinct model
  families (Figure~\ref{fig:skeleton-diff}). We begin with LLaMA~3, a dense Transformer that serves as
  the baseline: its per-layer skeleton of alternating attention and
  feedforward blocks, connected by residual paths and RMSNorm, is shared
  by the majority of post-2023 models. We then examine Mixtral, which
  replaces the dense feedforward layer with a Mixture-of-Experts
  dispatch, and DeepSeek-V3, which additionally replaces grouped-query
  attention with Multi-head Latent Attention. In each case we walk
  through the model-level implementation in vLLM and identify the
  sub-layer operations, their shapes, and their data dependencies. The
  goal is to make the similarities---and the precise points of
  divergence---concrete.

  \subsection{LLaMA 3: The Dense Baseline}
  \label{sec:llama}

  The four LLaMA releases~\cite{touvron2023llama,touvron2023llama2,grattafiori2024llama3,meta2025llama4}
  span major advances in training data (1.4\,T to $\sim$30\,T tokens),
  context length (2\,K to 10\,M), vocabulary (32\,K to 200\,K tokens),
  and alignment methodology---each a substantial research contribution.
  Yet from a compiler's perspective, the first three generations share the
  same computation graph: RMSNorm, RoPE, SwiGLU, and scaled dot-product
  attention.  The main structural knob is \texttt{num\_key\_value\_heads},
  which selects Multi-Head Attention (LLaMA~1) or Grouped-Query Attention
  (LLaMA~2 at 70B, LLaMA~3 at all sizes); the remaining differences---hidden
  dimension, layer count, FFN width, RoPE frequency base---are integer
  constants in a config struct.  The LLaMA~3 paper alone describes ten
  variants---base and instruct models at three scales, with incremental
  additions of multilingual, long-context, and tool-use capabilities---and
  vLLM serves all of them from a single file, \texttt{llama.py}, comprising
  roughly 330 lines of model logic.
  LLaMA~4 changes the graph: it adopts a Mixture-of-Experts
  feed-forward block and interleaved RoPE (iRoPE), placing it in
  the MoE equivalence class we examine in Section~\ref{sec:mixtral}.

  Table~\ref{tab:llama-params} lists the concrete dimensions for
  LLaMA~3 at three scales; the weight sizes and shape annotations
  in the rest of this section derive from these values.

  \begin{table}[h]
  \centering
  \small
  \begin{tabular}{@{}l r r r l@{}}
  \toprule
  \textbf{Parameter} & \textbf{8B} & \textbf{70B} & \textbf{405B} & \textbf{Compiler note} \\
  \midrule
  hidden\_size ($d$) & 4{,}096 & 8{,}192 & 16{,}384 & Tensor width throughout \\
  num\_attention\_heads & 32 & 64 & 128 & Query parallelism \\
  num\_kv\_heads & 8 & 8 & 8 & GQA ratio varies with scale \\
  head\_dim & 128 & 128 & 128 & $= d / \text{num\_heads}$ \\
  intermediate\_size & 14{,}336 & 28{,}672 & 53{,}248 & FFN width ($\approx 3.25$--$3.5\,d$) \\
  num\_layers & 32 & 80 & 126 & Loop trip count \\
  vocab\_size & 128{,}256 & 128{,}256 & 128{,}256 & Embedding \& LM-head width \\
  rms\_norm\_eps & $10^{-5}$ & $10^{-5}$ & $10^{-5}$ & Literal in the IR \\
  rope\_theta & 500{,}000 & 500{,}000 & 500{,}000 & RoPE frequency base \\
  \bottomrule
  \end{tabular}
  \caption{LLaMA~3 configuration across three scales. Scaling changes
           only the top six rows; the computation graph is identical.
           The deep-dive that follows uses the 8B values.}
  \label{tab:llama-params}
  \end{table}

  The forward pass of LLaMA~3 is shown in Listing~\ref{lst:llama-python}.
  It has three phases:
  an embedding lookup that maps each
  input token to a learned vector of dimension $d = 4096$ (for the 8B
  variant); a loop over $L$ identical decoder layers (32 for 8B, 80 for
  70B, 126 for 405B); and a final RMSNorm followed by a linear projection
  to the vocabulary. The hidden-state tensor has shape
  $[B, S, d]$ throughout---batch size, sequence length, model
  dimension---and this shape is preserved across all decoder layers
  (intermediate activations within attention and feed-forward sublayers
  temporarily use different dimensions).  From the
  compiler's perspective, the entire model is a single loop body applied
  $L$ times with different weights.

  \begin{figure}[h]
  \begin{lstlisting}[
    language=Python,
    basicstyle=\ttfamily\scriptsize,
    commentstyle=\color{gray},
    keywordstyle=\bfseries,
    numbers=left, numberstyle=\tiny\color{gray},
    frame=single,
    xleftmargin=1.5em,
    caption={LLaMA~3 forward pass (pseudocode based on vLLM's \texttt{llama.py}). Shape annotations
             assume the 8B variant ($d{=}4096$, 32 heads, 8 KV heads).},
    label={lst:llama-python}
  ]
def llama_forward(tokens, positions):
    x = embedding[tokens]             # [B,S] -> [B,S,4096]
    residual = zeros_like(x)          # [B,S,4096]
    for layer in layers:              # x 32 layers
        x, residual = rmsnorm_with_residual(x, residual, gamma1)
        x = attention(x, positions, kv_cache)
        x, residual = rmsnorm_with_residual(x, residual, gamma2)
        x = ffn(x)
    x = final_rmsnorm(x + residual)   # [B,S,4096]
    return x @ W_lm_head              # [B,S,4096] x [4096,128256]

def attention(x, positions, cache):
    Q, K, V = x @ W_qkv              # [B,S,4096] x [4096,6144]
    # split -> Q:[B,32,S,128] K:[B,8,S,128] V:[B,8,S,128]
    Q, K = rope(Q, K, positions)      # rotate pairs in-place
    K, V = cache.append(K, V)         # K,V now [B,8,T,128]
    # GQA: each KV head serves 4 query heads
    scores = (Q @ K.T) / sqrt(128)    # [B,32,S,T]
    probs = softmax(scores, causal)   # [B,32,S,T]
    out = probs @ V                   # [B,32,S,128]
    return out.merge_heads() @ W_o    # [B,S,4096] x [4096,4096]

def ffn(x):
    gate_up = x @ W_gate_up          # largest matmul; [B,S,4096] x [4096,28672]
    gate, up = split(gate_up, dim=-1) # each [B,S,14336]
    return (silu(gate) * up) @ W_down # SwiGLU; [B,S,14336] x [14336,4096]
  \end{lstlisting}
  \end{figure}

  \begin{figure*}[t]
  \centering
  \begin{tikzpicture}[
    op/.style={draw, rounded corners=1pt, minimum width=2.5cm,
               minimum height=0.5cm, font=\scriptsize\sffamily, align=center},
    kern/.style={draw, rounded corners=1pt, minimum width=2.8cm,
               minimum height=0.5cm, font=\scriptsize\sffamily, align=center, thick},
    matmul/.style={op, fill=white, draw=black},
    elem/.style={op, fill=white, draw=black, densely dashed},
    attn/.style={op, fill=white, draw=black, double, double distance=1pt},
    fused/.style={kern, fill=white, draw=black},
    arr/.style={-{Stealth[length=2.5pt]}, thick, black!50},
    fuse/.style={-{Stealth[length=2.5pt]}, densely dotted, thick, black!50},
    hdr/.style={font=\footnotesize\sffamily\bfseries},
    shp/.style={font=\sffamily\tiny, text=black!45},
    ftag/.style={font=\sffamily\tiny\itshape, text=black!60, anchor=west,
                 fill=white, draw=black!30, rounded corners=1.5pt, inner sep=1.5pt},
    grp/.style={draw=black!40, rounded corners=4pt, dashed, thick,
                fill=none, inner sep=3pt},
  ]

  \node[hdr] at (0, 0.6) {Logical ops (unfused)};

  \node[elem]   (l1) at (0, 0)     {Residual add};
  \node[elem]   (l2) at (0, -0.6)  {RMSNorm};
  \node[matmul] (l3) at (0, -1.3)  {Q projection};
  \node[matmul] (l4) at (0, -1.9)  {K projection};
  \node[matmul] (l5) at (0, -2.5)  {V projection};
  \node[elem]   (l6) at (0, -3.2)  {RoPE};
  \node[attn]   (l7) at (0, -3.9)  {$QK^\top$, softmax, ${\times}V$};
  \node[matmul] (l8) at (0, -4.6)  {O projection};
  \node[elem]   (l9) at (0, -5.3)  {Residual add};
  \node[elem]   (l10) at (0, -5.9) {RMSNorm};
  \node[matmul] (l11) at (0, -6.6) {Gate projection};
  \node[matmul] (l12) at (0, -7.2) {Up projection};
  \node[elem]   (l13) at (0, -7.9) {SiLU + element-wise mul};
  \node[matmul] (l14) at (0, -8.6) {Down projection};

  \draw[arr] (l1) -- (l2);
  \draw[arr] (l2) -- (l3);
  \draw[arr] (l3) -- (l4);
  \draw[arr] (l4) -- (l5);
  \draw[arr] (l5) -- (l6);
  \draw[arr] (l6) -- (l7);
  \draw[arr] (l7) -- (l8);
  \draw[arr] (l8) -- (l9);
  \draw[arr] (l9) -- (l10);
  \draw[arr] (l10) -- (l11);
  \draw[arr] (l11) -- (l12);
  \draw[arr] (l12) -- (l13);
  \draw[arr] (l13) -- (l14);

  \node[grp, fit=(l1)(l2)] {};
  \node[grp, fit=(l3)(l4)(l5)] {};
  \node[grp, fit=(l9)(l10)] {};
  \node[grp, fit=(l11)(l12)] {};

  \node[hdr] at (5.8, 0.6) {Kernel launches (vLLM)};

  \node[fused] (k1) at (5.8, -0.3)  {RMSNorm+residual};
  \node[fused] (k2) at (5.8, -1.9)  {QKV matmul\\{\tiny $[4096{,}6144]$}};
  \node[fused] (k3) at (5.8, -3.2)  {RoPE};
  \node[fused] (k4) at (5.8, -3.9)  {FlashAttention};
  \node[fused] (k5) at (5.8, -4.6)  {O matmul\\{\tiny $[4096{,}4096]$}};
  \node[fused] (k6) at (5.8, -5.6)  {RMSNorm+residual};
  \node[fused] (k7) at (5.8, -6.9)  {Gate+Up matmul\\{\tiny $[4096{,}28672]$}};
  \node[fused] (k8) at (5.8, -7.9)  {SiluAndMul};
  \node[fused] (k9) at (5.8, -8.6)  {Down matmul\\{\tiny $[14336{,}4096]$}};

  \draw[arr] (k1) -- (k2);
  \draw[arr] (k2) -- (k3);
  \draw[arr] (k3) -- (k4);
  \draw[arr] (k4) -- (k5);
  \draw[arr] (k5) -- (k6);
  \draw[arr] (k6) -- (k7);
  \draw[arr] (k7) -- (k8);
  \draw[arr] (k8) -- (k9);

  \node[ftag] at (3.2, -0.3)  {op.\ fusion};
  \node[ftag] at (3.2, -1.9)  {wt.\ stacking};
  \node[ftag] at (3.2, -3.9)  {tiled algo.};
  \node[ftag] at (3.2, -5.6)  {op.\ fusion};
  \node[ftag] at (3.2, -6.9)  {wt.\ stacking};
  \node[ftag] at (3.2, -7.9)  {op.\ fusion};

  \draw[fuse] (l1.east) -- (k1.west);
  \draw[fuse] (l2.east) -- (k1.west);
  \draw[fuse] (l3.east) -- (k2.west);
  \draw[fuse] (l4.east) -- (k2.west);
  \draw[fuse] (l5.east) -- (k2.west);
  \draw[fuse] (l6.east) -- (k3.west);
  \draw[fuse] (l7.east) -- (k4.west);
  \draw[fuse] (l8.east) -- (k5.west);
  \draw[fuse] (l9.east)  -- (k6.west);
  \draw[fuse] (l10.east) -- (k6.west);
  \draw[fuse] (l11.east) -- (k7.west);
  \draw[fuse] (l12.east) -- (k7.west);
  \draw[fuse] (l13.east) -- (k8.west);
  \draw[fuse] (l14.east) -- (k9.west);

  \node[shp] at (0, -9.2) {14 logical operations};
  \node[shp] at (5.8, -9.2) {9 kernel launches};

  \node[matmul, minimum width=0.6cm, minimum height=0.25cm, font=\tiny\ttfamily]
    (lg1) at (0.5, -9.8) {~};
  \node[font=\tiny\sffamily, right=0.03cm of lg1] {Matmul (solid)};
  \node[elem, minimum width=0.6cm, minimum height=0.25cm, font=\tiny\ttfamily]
    (lg2) at (2.8, -9.8) {~};
  \node[font=\tiny\sffamily, right=0.03cm of lg2] {Elem/reduce (dashed)};
  \node[attn, minimum width=0.6cm, minimum height=0.25cm, font=\tiny\ttfamily]
    (lg3) at (5.6, -9.8) {~};
  \node[font=\tiny\sffamily, right=0.03cm of lg3] {Attention (double)};
  \node[grp, minimum width=0.6cm, minimum height=0.25cm, font=\tiny\ttfamily]
    (lg4) at (8.2, -9.8) {~};
  \node[font=\tiny\sffamily, right=0.03cm of lg4] {Fused group};

  \end{tikzpicture}
  \caption{Fusion map for one LLaMA~3 decoder layer.
           Left: the 14 logical operations in the unfused computation
           graph (solid = matmul, dashed = elementwise, double = attention).
           Right: the 9 physical kernel launches after vLLM's
           hand-written fusions. Dashed boxes mark operations merged
           into a single kernel; labels between the columns identify the
           fusion strategy: \emph{weight stacking} (concatenate weight
           matrices into one GEMM), \emph{operator fusion} (merge
           adjacent elementwise ops into one kernel), or \emph{tiled
           algorithm} (FlashAttention's tiled computation that
           avoids materializing the full $S{\times}T$ score matrix).}
  \label{fig:llama-layer}
  \end{figure*}
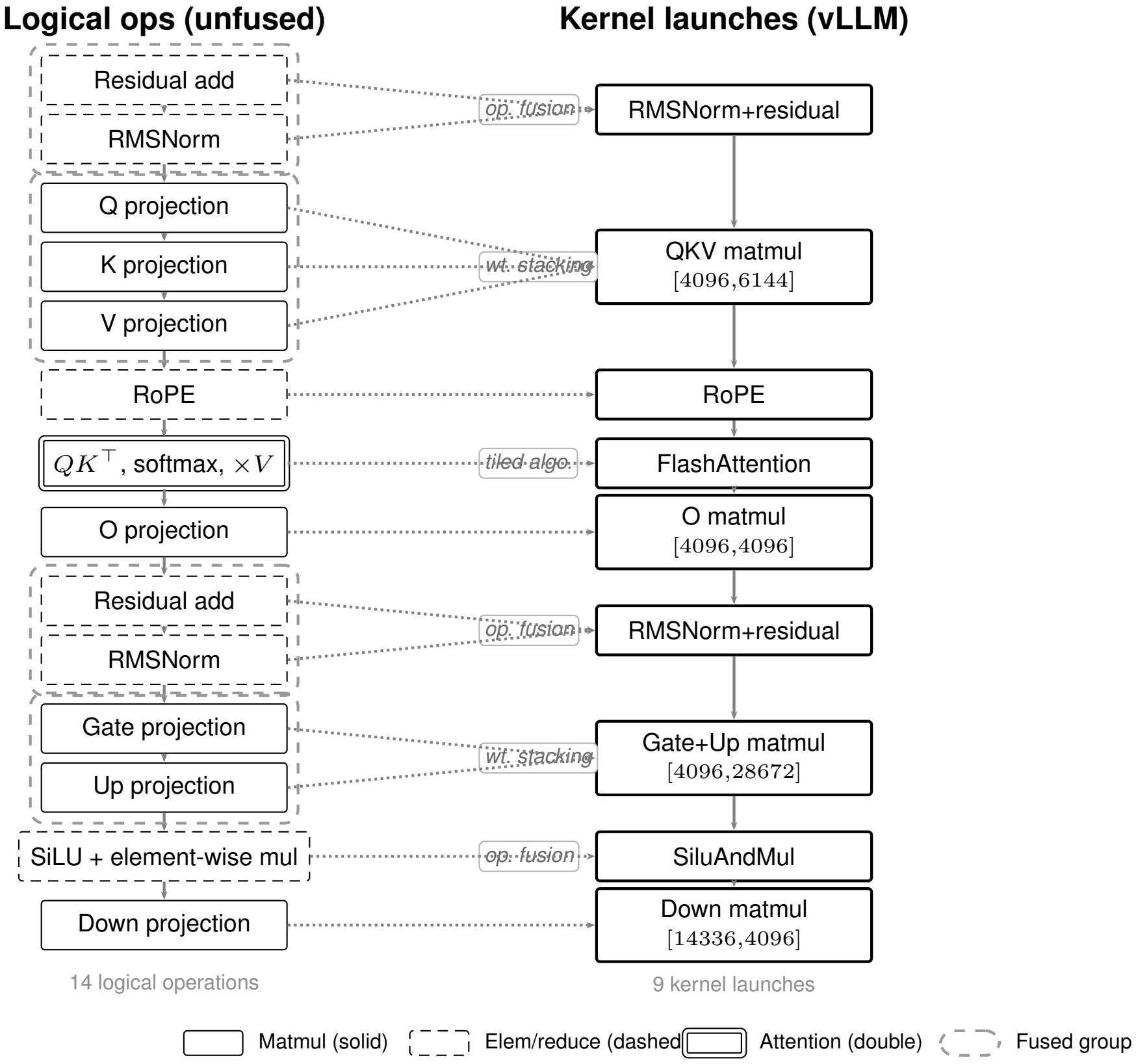

  Each decoder layer (Figure~\ref{fig:llama-layer}) repeats the same
  four-step pattern visible in the loop body of Listing~\ref{lst:llama-python}:
  (1)~RMSNorm fused with the residual addition;
  (2)~the \textbf{attention} function---QKV projection, RoPE, scaled
  dot-product attention, and output projection;
  (3)~a second RMSNorm-with-residual; and
  (4)~the \textbf{feedforward} function---gate and up projections, SiLU
  activation with element-wise gating, and down projection.
  RMSNorm and attention are separate calls; the listing reflects
  the actual vLLM code structure, where \texttt{rmsnorm\_with\_residual}
  runs at the loop level, not inside the attention or FFN functions.

  The serving framework does not execute the operations listed above
  individually.  vLLM applies several hand-written cross-operator fusions---merging
  adjacent operators into a single kernel to eliminate intermediate
  DRAM round-trips---that downstream compilers then receive as
  already-optimized kernels.
  The three QKV projections are merged into a single matmul via
  \texttt{QKVParallelLinear}, which concatenates $W_Q$, $W_K$, $W_V$
  along the output dimension; the gate and up projections are similarly
  merged via \texttt{MergedColumnParallelLinear} into one
  $[d, 2 \cdot d_{\text{ff}}]$ GEMM.
  SiLU activation and element-wise gating become a single
  \texttt{SiluAndMul} kernel; each residual addition is fused into the
  subsequent RMSNorm, eliminating a full read--write of the hidden-state
  tensor.
  FlashAttention absorbs $QK^\top$, softmax, and
  $\text{scores}{\times}V$ into one tiled kernel that avoids
  materializing the full $S{\times}T$ score matrix.

  Listing~\ref{lst:silu-triton} shows the operator-fusion case concretely.
  The unfused graph would write \texttt{silu(gate)} to global memory and
  read it back for the element-wise multiply; the fused Triton kernel
  performs both in a single pass with two loads and one store.

  \begin{figure}[ht]
  \begin{lstlisting}[
    language=Python,
    basicstyle=\ttfamily\scriptsize,
    commentstyle=\color{gray},
    keywordstyle=\bfseries,
    numbers=left, numberstyle=\tiny\color{gray},
    frame=single,
    xleftmargin=1.5em,
    caption={Fused SwiGLU activation Triton kernel from vLLM
             (\texttt{activation.py}). Each thread block processes one
             row: it loads the gate and up halves, applies SiLU with
             clamping, multiplies, and stores the result---eliminating
             the intermediate tensor that an unfused graph would
             materialize.},
    label={lst:silu-triton}
  ]
@triton.jit
def _swiglustep_and_mul_kernel(
    o_ptr, o_stride, x_ptr, x_stride,
    limit: tl.constexpr, d: tl.constexpr,
    BLOCK_SIZE: tl.constexpr,
) -> None:
    i = tl.program_id(axis=0).to(tl.int64)  # row index
    j = tl.program_id(axis=1)               # block index
    o_row_ptr = o_ptr + o_stride * i
    x_row_ptr = x_ptr + x_stride * i
    offsets = j * BLOCK_SIZE + tl.arange(0, BLOCK_SIZE)
    mask = offsets < d

    # --- Two loads: gate and up halves of the input ---
    gate = tl.load(x_row_ptr + offsets, mask=mask).to(tl.float32)
    up   = tl.load(x_row_ptr + offsets + d, mask=mask).to(tl.float32)

    # --- SiLU activation: x * sigmoid(x) ---
    gate_silu    = tl.sigmoid(gate) * gate
    # --- Clamp for numerical stability ---
    gate_clamped = tl.minimum(gate_silu, limit)
    up_clamped   = tl.minimum(tl.maximum(up, -limit), limit)

    # --- Fused multiply: SiLU(gate) * up in one pass ---
    result = gate_clamped * up_clamped
    result = result.to(x_ptr.dtype.element_ty)  # back to f16
    tl.store(o_row_ptr + offsets, result, mask=mask)  # one store
  \end{lstlisting}
  \end{figure}

  \subsection{Mixtral: Adding Sparse Experts}
  \label{sec:mixtral}

  Mixtral~8$\times$7B~\cite{jiang2024mixtral} provides a close
  comparison with LLaMA~3: its decoder layer is \emph{identical} to
  LLaMA~3's except that the dense SwiGLU feedforward block is replaced by
  a Mixture-of-Experts (MoE) dispatch over eight expert copies of the
  same SwiGLU network.
  In vLLM, \texttt{mixtral.py} (488~lines) reuses
  \texttt{LlamaAttention} unchanged; the new class is
  \texttt{MixtralMoE}, whose forward method is three lines of logic:
  compute router scores, select the top-$k$ experts per token, and
  dispatch to a fused MoE kernel.
  Table~\ref{tab:mixtral-params} lists the configuration; only two
  parameters are new relative to LLaMA~3
  (Table~\ref{tab:llama-params}): \texttt{num\_local\_experts} and
  \texttt{num\_experts\_per\_tok}.

  \begin{table}[h]
  \centering
  \small
  \begin{tabular}{@{}l r l@{}}
  \toprule
  \textbf{Parameter} & \textbf{Value} & \textbf{Compiler note} \\
  \midrule
  hidden\_size ($d$) & 4{,}096 & Same as LLaMA \\
  num\_attention\_heads & 32 & Same \\
  num\_kv\_heads & 8 & Same (GQA 4:1) \\
  head\_dim & 128 & Same \\
  intermediate\_size & 14{,}336 & Same \emph{per expert} \\
  num\_layers & 32 & Same \\
  vocab\_size & 32{,}000 & Smaller than LLaMA \\
  rms\_norm\_eps & $10^{-5}$ & Same \\
  rope\_theta & 1{,}000{,}000 & Different base \\
  \midrule
  \textbf{num\_local\_experts} & \textbf{8} & \textbf{Expert count (NEW)} \\
  \textbf{num\_experts\_per\_tok} & \textbf{2} & \textbf{Top-$k$ routing (NEW)} \\
  \bottomrule
  \end{tabular}
  \caption{Mixtral~8$\times$7B configuration. Bold rows are the only
           additions relative to LLaMA~3. Each expert has the same
           dimensions as LLaMA's single FFN; the eight copies multiply
           FFN weight memory by~$8\times$.}
  \label{tab:mixtral-params}
  \end{table}

  The entire attention half of each decoder layer---RMSNorm, QKV
  projection, RoPE, attention score computation, output projection,
  and post-attention RMSNorm---is structurally identical to LLaMA~3's
  forward pass shown in Listing~\ref{lst:llama-python}. The difference
  is confined to the FFN half, shown in Listing~\ref{lst:mixtral-python}.

  \paragraph{What changes: MoE dispatch.}
  The dense FFN is replaced by a router-gated dispatch over eight
  expert networks, each structurally identical to LLaMA's single SwiGLU
  block. The MoE forward pass proceeds as follows: (1)~a lightweight router
  matmul computes one score per expert per token
  ($[N, 4096] \times [4096, 8] \to [N, 8]$, where $N = B \times S$);
  (2)~a router softmax and top-2 selection choose two experts per token
  and renormalize their weights; (3)~tokens are permuted (scattered) so that
  tokens assigned to the same expert are contiguous in memory;
  (4)~each expert runs its own gate\_up projection, SiluAndMul, and
  down projection on its assigned tokens; (5)~expert outputs are
  gathered back to the original token order and weighted-summed.

  Listing~\ref{lst:mixtral-python} shows the MoE FFN in Python
  pseudocode; it replaces the three-line \texttt{ffn()} from
  Listing~\ref{lst:llama-python}. Listing~\ref{lst:mixtral-c} makes
  the data-dependent shapes explicit in C notation---the \texttt{?}
  dimensions are unknown at compile time.

  \begin{figure}[h]
  \begin{lstlisting}[
    language=Python,
    basicstyle=\ttfamily\scriptsize,
    commentstyle=\color{gray},
    keywordstyle=\bfseries,
    numbers=left, numberstyle=\tiny\color{gray},
    frame=single,
    xleftmargin=1.5em,
    caption={Mixtral MoE FFN (replaces LLaMA's dense \texttt{ffn()}).
             Each expert is a LLaMA-identical SwiGLU; the router
             selects 2 of 8 per token.},
    label={lst:mixtral-python}
  ]
def moe_ffn(x):                        # x: [N, 4096]
    scores = x @ W_gate               # [N,4096] x [4096,8] -> [N,8]
    probs  = softmax(scores, dim=-1)   # [N, 8]
    idx, weights = top_k(probs, k=2)   # idx:[N,2]  DATA-DEPENDENT
    # Permute: group tokens by expert assignment
    for e in range(8):
        tokens_e = x[idx == e]         # [?, 4096]  ? varies per expert
        gu = tokens_e @ W_gate_up[e]   # [?,4096] x [4096,28672]
        act = silu(gu[:14336]) * gu[14336:]  # [?, 14336]
        out_e = act @ W_down[e]        # [?,14336] x [14336,4096]
        # Scatter back with routing weight
        output[idx == e] += weights[e] * out_e
    return output                      # [N, 4096]
  \end{lstlisting}
  \end{figure}

  \begin{figure}[h]
  \begin{lstlisting}[
    language=C,
    basicstyle=\ttfamily\scriptsize,
    commentstyle=\color{gray},
    keywordstyle=\bfseries,
    numbers=left, numberstyle=\tiny\color{gray},
    frame=single,
    xleftmargin=1.5em,
    caption={Mixtral MoE FFN in C with explicit shapes. The \texttt{?}
             marks dimensions that are data-dependent: they change
             every forward pass based on router output.},
    label={lst:mixtral-c}
  ]
void moe_ffn(
    f16 x[N][4096],                   /* N = B*S tokens, flattened */
    f16 output[N][4096],
    /* MoE weights (this layer): */
    f16 W_gate[4096][8],              /* 0.06 MB - router (tiny!) */
    f16 W_gate_up[8][4096][28672],    /* 1,792 MB - 8x LLaMA's 224 */
    f16 W_down[8][14336][4096])       /* 896 MB  - 8x LLaMA's 112 */
{
  /* Step A: Router - negligible compute (<0.03% of layer) */
  matmul(x, W_gate, logits);          // [N,4096]x[4096,8] -> [N,8]
  topk_softmax(logits, &idx, &wt, k=2); // idx[N][2]: DATA-DEPENDENT

  /* Step B: Permute tokens by expert assignment */
  scatter_by_expert(x, idx, permuted); // [N*2, 4096] sorted by expert
  // expert_offsets[9]: cumulative count per expert

  /* Step C: Grouped GEMM - 8 experts, VARIABLE segment sizes */
  for (int e = 0; e < 8; e++) {
    int n_e = expert_offsets[e+1] - expert_offsets[e]; // ? tokens
    matmul(permuted_e[?][4096], W_gate_up[e], gu);   // ?x28672
    activated = silu(gu[:14336]) * gu[14336:];         // ?x14336
    matmul(activated[?][14336], W_down[e], out_e);    // ?x4096
  }
  /* Step D: Gather + weighted sum back to original order */
  weighted_scatter_add(out, idx, wt, output); // [N, 4096]
}
  \end{lstlisting}
  \end{figure}

  \subsection{DeepSeek-V3: Latent Attention and Scaled MoE}
  \label{sec:deepseek}

  DeepSeek-V3~\cite{deepseekv3} is the first model in our progression that
  diverges from the LLaMA skeleton in \emph{both} halves of the decoder
  layer: the attention block replaces Grouped-Query Attention with
  Multi-head Latent Attention (MLA)~\cite{deepseekv2}, and the
  feedforward block scales the Mixture-of-Experts design from Mixtral's
  8~experts to 256~routed experts plus one shared (always-active) expert.
  At 671B total parameters (37B activated per token), it is an order of
  magnitude larger than either LLaMA~3~8B or Mixtral~8$\times$7B, yet the
  per-layer structure remains a pair of sub-blocks connected by
  residual paths and RMSNorm---the same skeleton seen throughout this paper.

  Table~\ref{tab:deepseek-params} lists the configuration.  The model
  introduces several parameters with no counterpart in LLaMA or Mixtral,
  all related to the two new mechanisms.

  \begin{table}[h]
  \centering
  \small
  \begin{tabular}{@{}l r l@{}}
  \toprule
  \textbf{Parameter} & \textbf{Value} & \textbf{Compiler note} \\
  \midrule
  hidden\_size ($d$)         & 7{,}168  & Tensor width throughout \\
  num\_attention\_heads       & 128      & All heads share latent KV \\
  head\_dim (content)         & 128      & $d_h$ = qk\_nope\_head\_dim \\
  head\_dim (RoPE)            & 64       & $d_h^R$ = qk\_rope\_head\_dim \\
  v\_head\_dim                & 128      & Value head dimension \\
  kv\_lora\_rank ($d_c$)      & 512      & \textbf{KV compression dim (NEW)} \\
  q\_lora\_rank ($d_c'$)      & 1{,}536  & \textbf{Query compression (NEW)} \\
  num\_layers                  & 61       & Loop trip count \\
  vocab\_size                  & 129{,}280 & Embedding/LM-head width \\
  rms\_norm\_eps               & $10^{-6}$ & Same formula, different $\varepsilon$ \\
  rope\_theta                  & 10{,}000  & RoPE frequency base \\
  \midrule
  \textbf{n\_routed\_experts}  & \textbf{256} & \textbf{Routed expert count (NEW)} \\
  \textbf{n\_shared\_experts}  & \textbf{1}   & \textbf{Always-active expert (NEW)} \\
  \textbf{num\_experts\_per\_tok} & \textbf{8} & \textbf{Top-$k$ routing (NEW)} \\
  \textbf{moe\_intermediate\_size} & \textbf{2{,}048} & \textbf{Per-expert FFN width (NEW)} \\
  first\_k\_dense\_replace     & 3        & First 3 layers use dense FFN \\
  \bottomrule
  \end{tabular}
  \caption{DeepSeek-V3 configuration. Bold rows are parameters absent
           from both LLaMA and Mixtral. The MLA parameters ($d_c$,
           $d_c'$, split head dimensions) replace GQA's simple
           \texttt{num\_kv\_heads}; the MoE parameters scale from
           Mixtral's 8~experts to 256 plus a shared expert.}
  \label{tab:deepseek-params}
  \end{table}

  \paragraph{What is identical.}
  The outermost structure---RMSNorm, residual add, RMSNorm, residual
  add---is unchanged. The RoPE positional encoding applies to a subset
  of the key dimensions (the 64-dimensional ``RoPE heads''), but the
  formula is the same as LLaMA's. The activation function in each expert
  FFN is SwiGLU, identical in form to LLaMA and Mixtral.
  RMSNorm uses $\varepsilon = 10^{-6}$ rather than $10^{-5}$,
  but the operation is the same single-line formula.

  \paragraph{What changes: Multi-head Latent Attention.}
  Standard GQA (LLaMA, Mixtral) projects the hidden state into separate
  K and V tensors and caches them at every position. With 128~heads and
  $d_h = 128$, full Multi-Head Attention would cache $128 \times 128 \times 2
  = 32{,}768$ elements per token per layer---prohibitive at long context
  lengths.

  MLA replaces this with a low-rank scheme. A single down-projection
  compresses the hidden state into a compact latent vector
  $c_t = W^{DKV} h_t$, where $W^{DKV} \in \mathbb{R}^{d_c \times d}$
  and $d_c = 512$. This 512-element vector is what gets cached---not
  the full per-head K and V tensors. At attention time, up-projections
  recover the full key and value tensors from the cached latent:
  $K_t = W^{UK} c_t$, $V_t = W^{UV} c_t$. These up-projections are
  not cached; they are recomputed at every attention step.
  Because the latent $c_t$ is position-independent (it compresses
  content, not position), a separate small key component carries
  positional information:
  $k_t^R = \text{RoPE}(W^{KR} h_t)$, with $d_h^R = 64$ per head.
  This RoPE key is also cached alongside $c_t$.

  The KV cache per token per layer reduces from 32{,}768 elements (full
  MHA) to $d_c + n_h \times d_h^R = 512 + 128 \times 64 = 8{,}704$
  elements---a $3.8\times$ compression. At 128K context and 61~layers
  in bf16, this is the difference between $\sim$512\,GB and
  $\sim$136\,GB of KV cache.

  The attention score computation ($QK^\top$, softmax, $\times V$) and
  output projection remain structurally the same as in LLaMA; only the
  QKV projection and cache logic change.

  \paragraph{What changes: scaled MoE with shared experts.}
  The MoE FFN scales from Mixtral's 8~experts to 256~routed experts,
  with top-8 selection per token. Additionally, one \emph{shared expert}
  runs on every token unconditionally---its output is added before the
  weighted combination of the 8~routed experts. The per-token FFN output
  is:
  \[
    \text{FFN}(x) = \text{FFN}_{\text{shared}}(x) +
      \sum_{i \in \text{top-}8(x)} g_{i} \cdot \text{FFN}_i(x)
  \]
  where $g_i$ are the renormalized routing weights.

  Each expert (shared and routed alike) is a SwiGLU network with
  intermediate size 2{,}048---roughly 7$\times$ narrower than LLaMA's
  14{,}336 or Mixtral's per-expert width. The model compensates with
  volume: 9~active experts $\times$ 2{,}048 = 18{,}432 effective
  intermediate width, comparable to a single dense FFN of the same
  hidden size.

  The routed experts use the same fused grouped-GEMM kernel as
  Mixtral, scaled from 8 to 256 experts.

  \paragraph{MoE compilation characteristics at scale.}
  The 256-expert design amplifies Mixtral's compilation characteristics
  and introduces new ones:

  \begin{itemize}[nosep,leftmargin=*]
    \item \textbf{Extreme sparsity.}
      Each token activates 8 of 256 experts (3.1\%), compared to Mixtral's
      2 of 8 (25\%). The per-expert token counts are smaller and more
      variable, making grouped GEMM tile selection harder. Many experts may
      receive zero tokens in a given batch.
    \item \textbf{Shared expert path.}
      The unconditional shared expert runs a dense SwiGLU in parallel with
      the routed dispatch. The runtime must schedule these two independent
      dataflows---one dense, one sparse---and merge their results. This
      is a fork-join pattern that Mixtral does not have.
  \end{itemize}

  \section{The Compilation Landscape}
  \label{sec:compilation-landscape}

  The preceding sections described three model families in detail.
  This section steps back and asks: how many distinct compilation
  targets do all these models actually represent?

  The answer is far fewer than the model count suggests.
  Of the 3.1~million models on Hugging Face, roughly 700{,}000 are
  Transformer-based. These trace back to 18~frontier architecture
  families (Table~\ref{tab:landscape}), which fall into four
  compilation equivalence classes
  (Table~\ref{tab:equiv-classes}), served by twelve kernel
  families (Table~\ref{tab:kernel-inventory}).

  \begin{table}[t]
  \centering
  \footnotesize
  \newcolumntype{Y}{>{\raggedright\arraybackslash}X}
  \begin{tabularx}{\columnwidth}{@{}l Y Y@{}}
  \toprule
  \textbf{Class} & \textbf{Models}
    & \textbf{New kernel patterns} \\
  \midrule
  Dense
    & GPT-2, GPT-3, BLOOM, LLaMA 1/2/3, Mistral, Qwen~2$^\dagger$, Phi-3, Gemma 1/2, Falcon, PaLM
    & None (baseline) \\
  \addlinespace
  Dense+MoE
    & Mixtral, Qwen~2-MoE$^\dagger$
    & Fused grouped-GEMM, router dispatch \\
  \addlinespace
  MLA+MoE
    & DeepSeek-V2/V3, Kimi~K2
    & Compress/expand projections, fused grouped-GEMM \\
  \addlinespace
  Hybrid
    & Jamba
    & SSM scan kernel \\
  \bottomrule
  \end{tabularx}

  \medskip
  {\scriptsize $^\dagger$Qwen~2 ships both dense and MoE variants;
  the 57B-A14B variant belongs to Dense+MoE.}

  \caption{Compilation equivalence classes for the 18~frontier model
           families in Table~\ref{tab:landscape}. Models within a
           class share the same kernel families; they differ in
           normalization (RMSNorm or LayerNorm), positional encoding
           (RoPE, ALiBi, or learned), and activation function
           (SwiGLU, GeGLU, or GELU). The ``New kernel patterns''
           column lists what each class adds relative to Dense.}
  \label{tab:equiv-classes}
  \end{table}

  The Dense models---the largest group---share the same
  per-layer skeleton (Figure~\ref{fig:skeleton-diff}), with
  normalization, positional encoding, and activation as minor
  variants (LayerNorm vs.\ RMSNorm, learned vs.\ RoPE, GELU vs.\
  SwiGLU). Each successive compilation class adds a small number of new kernel
  patterns: Dense+MoE adds a fused grouped-GEMM for expert dispatch,
  MLA+MoE adds compress/expand projections on top of that, and
  Jamba adds an SSM scan kernel.
  The first three classes are defined by two axes---attention mechanism
  and feedforward type.  The Hybrid class (Jamba) breaks this scheme:
  it interleaves SSM layers with standard attention layers, introducing
  a third axis (layer type).  We retain it as a separate class because
  the SSM scan kernel it requires has no counterpart in the other three.

  \begin{table*}[t]
  \centering
  \small
  \begin{tabular}{@{}l r l l@{}}
  \toprule
  \textbf{Kernel family} & \textbf{Var.}
    & \textbf{What drives variation}
    & \textbf{Classes} \\
  \midrule
  Attention           & 5  & Execution regime$^a$          & All \\
  RMSNorm             & 7  & Fusion + quantization$^b$     & D$^*$ DM ML H \\
  LayerNorm           & 1  & ---                           & D$^{\dagger}$ \\
  RoPE                & 3  & Fusion (QK-norm, MLA write)   & All$^c$ \\
  SiluAndMul          & 6  & Quantization (fp8, int8)      & D DM ML H \\
  GeluAndMul          & 1  & ---                           & D$^{\ddagger}$ \\
  GEMM                & ---& Shape, precision, batching    & All \\
  Fused MoE           & 8  & Expert count, quant.\ format  & DM ML \\
  KV cache mgmt.      & 13 & GQA vs.\ MLA, fp8, fused RoPE& All \\
  Softmax             & 3  & Online vs.\ standard          & All \\
  Embedding / LM head & 2  & Vocab-parallel variant        & All \\
  SSM scan            & 1  & ---                           & H \\
  \bottomrule
  \end{tabular}

  \medskip
  {\scriptsize
  D\,=\,Dense, DM\,=\,Dense+MoE, ML\,=\,MLA+MoE, H\,=\,Hybrid.\\
  $^a$Prefill / decode / unified / chunked / prefix.
  $^b$Residual-add fusion, fp8, RoPE fusion.
  $^c$Variant~3 is MLA-only.\\
  $^*$Most Dense-class models; GPT-2/3, BLOOM, PaLM, Falcon use
  LayerNorm instead.
  $^{\dagger}$GPT-2/3, BLOOM, PaLM, Falcon.
  $^{\ddagger}$Gemma, Phi (GeGLU models).}

  \caption{Kernel families in vLLM~v0.9 that serve the entire model
           landscape. The ``Classes'' column indicates which compilation
           classes (Table~\ref{tab:equiv-classes}) require the kernel;
           a class is listed if at least one model in it uses the kernel.
           Variant counts reflect distinct kernel
           implementations (not tile-size configurations).
           The dominant source of kernel specialization is execution
           regime and quantization format, not model architecture.}
  \label{tab:kernel-inventory}
  \end{table*}

  Table~\ref{tab:kernel-inventory} lists the kernel families in
  vLLM~v0.9 that serve all 18~model families. Model architecture
  determines \emph{which} kernel families are needed (GQA vs.\ MLA
  attention, dense vs.\ MoE FFN), but \emph{within} each family
  the variants are driven by execution regime (prefill vs.\ decode)
  and quantization format---not by which model calls them.
  The Triton attention kernels illustrate this concretely: vLLM ships
  five distinct implementations, yet every one computes the same
  inner product $\mathbf{q}\!\cdot\!\mathbf{k}$; they differ in
  query shape (single-token decode vs.\ multi-token prefill), KV memory
  layout (contiguous vs.\ paged), mask composition (causal, sliding
  window, multimodal prefix), score transforms (scaling, logit capping,
  ALiBi bias), and reduction strategy (single-pass vs.\ split-KV
  merge).
  The same RMSNorm kernel serves LLaMA, Mixtral, and DeepSeek-V3;
  its seven variants exist because of what is fused before and after,
  not because of the model.
  A new model that uses GQA attention and a gated FFN---another
  Dense-class member---requires no new kernels at all.

  For a compiler writer, the implication is that supporting a new
  model family is primarily a matter of identifying which compilation
  class it belongs to and focusing optimization effort on the
  kernel families and variation axes that class requires.
  The MoE and MLA classes do introduce specific compilation
  challenges---data-dependent routing creates dynamic shapes and
  requires grouped-GEMM support for MoE, while MLA's low-rank
  decomposition changes the KV cache layout and adds
  recomputation---but these are bounded extensions to the Dense
  baseline, not fundamentally different compilation problems.

  \section{Related Work}
  \label{sec:related}

  \paragraph{Model architectures.}
  The Transformer~\cite{vaswani2017attention} established the
  attention-feedforward skeleton that all models in this paper share.
  Subsequent work introduced the individual components we track:
  Grouped-Query Attention~\cite{ainslie2023gqa},
  Multi-head Latent Attention~\cite{deepseekv2},
  RoPE~\cite{su2021roformer}, RMSNorm~\cite{zhang2019rmsnorm},
  gated FFNs~\cite{dauphin2017glu,shazeer2020glu}, and sparse
  Mixture-of-Experts routing~\cite{shazeer2017moe,fedus2022switch}.
  FlashAttention~\cite{dao2022flashattention,dao2023flashattention2,shah2024flashattention3}
  showed that attention can be computed in tiles that fit in SRAM,
  using an online softmax that maintains running statistics across
  key--value blocks so the $S{\times}T$ score matrix is never
  materialized in HBM---an algorithmic rewrite, not a local fusion,
  and one that remains hand-written in practice.

  \paragraph{Ecosystem-scale analyses.}
  Laufer et al.~\cite{laufer2025anatomy} analyze two million Hugging
  Face models and document the derivative families that cluster around
  a small set of architectural roots.
  Horwitz et al.~\cite{horwitz2025atlas} represent models and their
  transformations as a genealogy graph.
  Our contribution is complementary: we project the same ecosystem
  into compilation space and show that architectural reuse collapses
  further into a small set of kernel families.

  \paragraph{Compilation paths.}
  Models reach hardware through
  vLLM~\cite{kwon2023vllm},
  \texttt{torch.compile}/Inductor~\cite{ansel2024pytorch2}, and
  Triton~\cite{tillet2019triton}.
  Alternative paths include \texttt{torch.export} through
  Torch-MLIR to MLIR dialects~\cite{lattner2021mlir},
  JAX through StableHLO to XLA,
  and framework-independent routes through
  TVM~\cite{chen2018tvm} and TensorIR~\cite{feng2023tensorir}.
  Hexagon-MLIR~\cite{absar2026hexagonmlir} demonstrates one viable
  non-GPU path, lowering Triton kernels and PyTorch subgraphs to
  MLIR's \texttt{linalg} abstraction---whose fusion
  semantics~\cite{absar2024linalgfusion} and category-level
  operations~\cite{absar2026linalgcategory} provide the intermediate
  representations for this lowering---then tiling for on-chip SRAM,
  vectorizing for HVX, and double-buffering DMA transfers, applying
  the same kernel families identified in this paper to a qualitatively
  different memory hierarchy.
  Megakernel
  approaches~\cite{nobubbles2025,cheng2025mpk,dong2026adamk}
  fuse multiple operators into larger kernels to reduce launch
  overhead at the cost of increased
  synchronization and register pressure---a tradeoff that becomes
  tractable when the underlying computational patterns are bounded.

  \section{Conclusion}
  \label{sec:conclusion}

  Three million models, four compilation classes, twelve kernel
  families. The explosive growth of the model landscape, when
  projected into compilation space, collapses into a bounded problem:
  most published models are weight-level derivatives that preserve
  their base model's computation graph
  (Table~\ref{tab:fanout}), and the decoder-only LLM families that
  dominate current deployment share a common per-layer skeleton,
  diverging along two principal axes: attention mechanism and
  feedforward type (Table~\ref{tab:equiv-classes}).
  We classify eighteen frontier families into four compilation
  classes, analyze the kernel families that serve them, and
  trace the per-layer compilation structure of one representative
  from each of the three largest classes---LLaMA~3, Mixtral,
  and DeepSeek-V3---through
  vLLM's implementations and hand-fused kernels.
  Bounded does not mean easy---within each kernel family, the
  variants are driven by execution regime
  (prefill vs.\ decode), quantization format (fp16, fp8, int8),
  and fusion context, totaling roughly fifty distinct
  implementations (Table~\ref{tab:kernel-inventory})---but a compiler
  team that invests in these axes covers the vast majority of deployed
  models, regardless of how many new model names appear on Hugging
  Face.
  The result is a structured map from three million models to a
  bounded compilation surface---four equivalence classes and twelve
  kernel families---that compiler teams can target systematically.

  \paragraph{Acknowledgments.}
  We thank Richard Lethin for discussions on the low-entropy structure
  of model ecosystems and for feedback on earlier drafts of this paper.

  \bibliographystyle{plain}
  \bibliography{reference_arxiv}

  \end{document}